\documentclass[
    aip,
    jcp,
    reprint,
    superscriptaddress,
    floatfix,
    longbibliography,
]{revtex4-2}

\usepackage[utf8]{inputenc}
\usepackage[T1]{fontenc}

\usepackage{amsmath}
\usepackage{bm}
\usepackage{mathrsfs}

\usepackage{graphicx}
\usepackage{dcolumn}
\usepackage{booktabs}
\usepackage{multirow}

\usepackage[caption=false]{subfig}

\usepackage{microtype}
\usepackage{ragged2e}
\usepackage{verbatim}
\usepackage{url}
\usepackage{balance}
\usepackage{etoolbox}

\DeclareUnicodeCharacter{2212}{-}

\usepackage{hyperref}

\hypersetup{
    colorlinks=true,
    linkcolor=blue,
    citecolor=magenta,
    urlcolor=blue,
    pdfborder={0 0 0}
}

\makeatletter
\def\@email#1#2{%
    \endgroup
    \patchcmd{\titleblock@produce}
        {\frontmatter@RRAPformat}
        {\frontmatter@RRAPformat
         {\produce@RRAP{*#1\href{mailto:#2}{#2}}}
         \frontmatter@RRAPformat}
        {}{}
}%
\makeatother

\begin{document}
\preprint{AIP/123-QED}

\title{A reduced-cost relativistic EA-EOM-CCSD(T)(a)\texorpdfstring{$^{*}$}{*} method based on projected state-specific frozen natural spinors}
\author{Mrinal Thapa}
\affiliation{\small Department of Chemistry, Indian Institute of Technology Bombay, Powai, Mumbai 400076, India}

\author{Sujan Mandal}
\affiliation{\small Department of Chemistry, Indian Institute of Technology Bombay, Powai, Mumbai 400076, India}

\author{Achintya Kumar Dutta*}
\email[e-mail: ]{achintya@chem.iitb.ac.in}
\affiliation{\small Department of Chemistry, 
Indian Institute of Technology Bombay, Powai, Mumbai 400076, India}

\date{\today}

\begin{abstract}
We present an efficient implementation of a perturbative triples correction for relativistic equation-of-motion coupled-cluster (EOM-CC) calculations of electron-attached states, based on the exact two-component atomic mean-field (X2CAMF) Hamiltonian and Cholesky decomposition (CD). The virtual space is truncated using projected state-specific frozen natural spinors, which reduces the computational cost without a significant loss of accuracy. The method is tested on the electron affinities (EAs) of the coinage-metal and halogen atoms and the silver halides (AgX, X = Cl, Br, and I), and on the low-lying excitation energies (EEs) of the alkali-metal atoms (K, Rb, and Cs) and the group 12 metal hydrides (MH, M = Zn, Cd, and Hg). The resulting EA-EOM-CCSD(T)(a)$^{*}$ method gives a mean absolute error (MAE) of about 0.01~eV with respect to EA-EOM-CCSDT for the halogen atoms and an MAE of about 0.05~eV with respect to experiment for the halogen and coinage-metal atoms. For the diatomic molecules, the adiabatic EAs and EEs from EA-EOM-CCSD(T)(a)$^{*}$ are, in general, closer to experiment than those from EA-EOM-CCSD. The CD-based X2CAMF results agree with the four-component values to within 0.01~eV, and the projected natural-spinor scheme reproduces the canonical EAs closely at the chosen truncation thresholds.

\end{abstract}

\maketitle

\section{\label{sec:level1}Introduction}
Electron affinity (EA) is a fundamental property of atoms and molecules, which measures their ability to bind an additional electron. It determines the stability of anions and plays an important role in chemical reactivity, charge-transfer processes, and the electronic properties of materials. Recent experiments have measured EAs with very high precision, even for the radioactive astatine atom,\cite{At_2020, O2_2022, Ce_2024, Cl_EA_2025, Se_2026} and these values provide stringent benchmarks for theoretical methods. For systems containing heavy elements, the EA is sensitive to both relativistic effects and electron correlation, and the two need to be treated on an equal footing. Relativistic coupled-cluster (CC) theory\cite{cizekCorrelationProblemAtomic1966, CCSD1972, CCSD_rel_1990, RELCCSD_1992} provides a systematically improvable framework for this purpose.

The most straightforward way to obtain the EA within relativistic CC theory is the $\Delta$CC approach, in which the neutral and the anionic states are calculated separately and the EA is obtained as the energy difference.\cite{1985_1st_EA_Delta, 1st_Delta_EA_calc_1985, 1st_rel_EA_1996, 2015_EA_rel, 2024_Lr} The $\Delta$CC approach gives very good results for the ground state of the anion. However, many anionic states are not bound at the mean-field level and can undergo variational collapse. Jordan and co-workers have shown that the variational collapse of the reference wave function cannot be cured even by a CCSD(T) treatment of electron correlation.\cite{Voora2017} Therefore, the $\Delta$CC approach may not be suitable for many of the electron-attached states. The Fock-space multireference coupled-cluster (FSCC) method provides a direct alternative. In the (1,0) sector of the Fock space, one electron is added to a closed-shell $N$-electron reference, and all the electron-attached states spanned by the model space are obtained simultaneously by diagonalizing an effective Hamiltonian. The relativistic FSCC method was developed by Eliav, Kaldor, and co-workers based on the Dirac--Coulomb--Breit Hamiltonian\cite{Eliav_1993, Eliav1994_Au} and was later extended to molecules.\cite{1998_EE, Visscher2001} The intruder-state problem, which limits the size of the model space in conventional FSCC, was largely removed in the intermediate Hamiltonian (IH) formulation.\cite{Landau1999_IH, Landau2000_IH} The relativistic IH-FSCC method has since been used to obtain accurate EAs of the alkali atoms up to element 119.\cite{Landau2001_EA, Eliav2005_XIH} The (1,0) sector also gives access to the excited states of systems that can be described as a single electron outside a closed shell, such as the alkali atoms and the group 12 monohydrides, starting from the corresponding closed-shell cations.\cite{Eliav1993_K, 1998_EE}

The electron-attachment equation-of-motion CC (EA-EOM-CC) method\cite{roweEquationsofMotionMethodExtended1968, EA_EOM_CCSD_1995, 1995_EA_EOM_bartlett} is closely related to FSCC. In EA-EOM-CC, the electron-attached states are obtained by diagonalizing the similarity-transformed Hamiltonian $\bar{H}$ in the space of $1p$ and $2p1h$ determinants, and no model space has to be chosen in advance. Relativistic EA-EOM-CCSD has been implemented by several groups.\cite{PATHAK2016_EA, Shee_2018} For the one-valence sectors, the two methods are equivalent. In fact, for the principal peaks, EA-EOM-CCSD gives the same attachment energies as the IH formulation of the (1,0) sector of FSCC.\cite{Bartlett_Musial_2007, Shee_2018}

The singles and doubles approximation, however, is often not sufficient for quantitative EAs, and triple excitations have to be included.\cite{10.1063/1.1527013, HIRATA2000459} The ground-state CCSD calculation scales as $\mathcal{O}(n^6)$ and the EOM step as $\mathcal{O}(n^5)$, where $n$ is the size of the basis set. The full inclusion of triples leads to the EA-EOM-CCSDT method, which scales as $\mathcal{O}(n^8)$ for the ground state and $\mathcal{O}(n^7)$ for the attachment step. In the relativistic domain, full triples calculations for the (1,0) sector have mostly been performed within the FSCC framework. Oleynichenko \textit{et al.} implemented the relativistic FSCCSDT method for the particle sectors,\cite{sym12071101} which has been used to calculate the EAs of superheavy elements.\cite{Kaygorodov2022} The corresponding hole sectors have been implemented only recently.\cite{fsccsdt} Much earlier, Hughes and Kaldor had shown the importance of triples in FSCC calculations of the EAs of halogen atoms.\cite{Hughes1993_EA} Because of the high computational cost and the large storage requirement for the triples amplitudes, such calculations are still restricted to atoms and very small molecules.

Several approximate triples schemes have been proposed to reduce the cost. It should be noted that although EA-EOM-CCSD and FSCCSD are equivalent, the partial triples correction schemes developed in the two frameworks are not. In FSCC, the triples correction is generally added to the effective Hamiltonian, so that all the roots in the model space are corrected in a single diagonalization. The FSCCSD+T*(3) approach of Bernholdt and Bartlett\cite{Bernholdt1999} and the third-order triples correction proposed by Dutta \textit{et al.} for the (0,1) sector\cite{Dutta2015_FSCC_T} belong to this category. The latter scales as $\mathcal{O}(n^6)$, avoids the storage of triples amplitudes, and does not need separate left and right eigenvectors for each root. In EOM-CC, on the other hand, the triples corrections are state-specific and are evaluated from the left and right eigenvectors of each target state, as in the EOM-CCSD* method\cite{CCSD_star_1996, CCSD_star_1997, stanton_1999} and related approaches.\cite{CR_CCSDt2004, MUSIAL2004209} As a result, the two families of methods include different sets of triples contributions, and the attachment energies obtained from them are in general not the same, even though their parent CCSD-level models are identical.\cite{Dutta2015_FSCC_T}

Among the partial triples correction schemes for EOM-CC, the EOM-CCSD(T)(a)$^{*}$ method of Matthews and Stanton\cite{CCSDTA_2016} has been particularly successful. It includes the effect of triples on both the ground and the target states through a lowest-order perturbative correction beyond CCSD. The iterative cost is the same as that of EOM-CCSD, and only a non-iterative $\mathcal{O}(n^7)$ step is added. The EA variant was benchmarked by Jagau\cite{Jagau_2018} and gives a good compromise between accuracy and cost. In the relativistic EOM-CC framework, however, triples have so far been included mainly for excitation and ionization energies. The general-order relativistic CC implementation of K{\'a}llay and co-workers\cite{Nataraj2010, Kallay2011} is available through the MRCC--DIRAC interface.\cite{MRCC2020} It allows EOM-CC calculations of excitation energies with full triples and even higher excitations, and has been used to obtain accurate excitation energies of atoms such as Zn.\cite{Chamoli2024} Cheng has studied non-iterative triples corrections to relativistic EOM-CCSD excitation energies using the X2CAMF Hamiltonian.\cite{Cheng2019_TA} For ionization, DePrince and co-workers have reported two-component IP-EOM-CC calculations with triple excitations,\cite{deprinceip} and we have recently implemented both full and partial triples corrections to the relativistic IP-EOM-CC method.\cite{Thapa_2026} However, to the best of our knowledge, no full or partial triples correction to the relativistic EA-EOM-CC method has been reported so far. Apart from the $\Delta$CC approach, relativistic EA calculations with triples have mainly been performed within the FSCC framework, which, as discussed above, remains restricted to small systems and modest basis sets because of its high cost. The aim of the present paper is to develop a low-cost triples correction scheme for the relativistic EA-EOM-CC method that can be applied to atoms and molecules containing heavy elements with large basis sets.

\section{\label{sec:level2}Theory and Computational Details}
\subsection{Relativistic EA-EOM-CCSDT}
Relativistic effects can be treated very accurately using the four-component (4c) Dirac--Coulomb Hamiltonian.\cite{dyallIntroductionRelativisticQuantum2007} In the occupation-number representation, the Hamiltonian can be written as
\begin{equation}
\hat{H}^{4c} = \sum_{pq} h^{4c}_{pq} \, \hat{a}^\dagger_p \hat{a}_q + \frac{1}{4} \sum_{pqrs} g^{4c}_{pqrs} \, \hat{a}^\dagger_p \hat{a}^\dagger_q \hat{a}_s \hat{a}_r ,
\label{eq:full4cH}
\end{equation}
where $h^{4c}_{pq}$ and $g^{4c}_{pqrs}$ are the one-electron integrals and the antisymmetrized two-electron integrals, respectively. Within the no-pair approximation,\cite{sucher1980} the indices $p,q,r,s$ run only over the positive-energy spinors.

Starting from the Dirac--Hartree--Fock (DHF) determinant $\left| \Psi_{0} \right\rangle$, the CC wave function for the $N$-electron ground state is parametrized as\cite{cizekCorrelationProblemAtomic1966, CCSD1972, lindroth_1988, visccher1996, Visscher2001}
\begin{equation}
\label{eqn2}
    \left| \Psi_{\text{CC}} \right\rangle = e^{\hat{T}}\left| \Psi_{0} \right\rangle .
\end{equation}
The cluster operator $\hat{T}$ is written as a sum of $n$-fold excitation operators $\hat{T}_n$, which in second quantization are given by
\begin{equation}
\label{eqn4}
{{\hat{T}}_{n}}=
\sum\limits_{\begin{smallmatrix} 
i<j<k<\cdots \\ 
a<b<c<\cdots 
\end{smallmatrix}}
{t_{ijk\cdots}^{abc\cdots}
\left\{
\hat{a}_{a}^{\dagger}
\hat{a}_{b}^{\dagger}
\hat{a}_{c}^{\dagger}\cdots
\hat{a}_{k}
\hat{a}_{j}
\hat{a}_{i}
\right\}}\,.
\end{equation}
Here, $t_{ijk\cdots}^{abc\cdots}$ are the cluster amplitudes, $\hat{a}^{\dagger}$ and $\hat{a}$ are the creation and annihilation operators, and the curly braces denote normal ordering with respect to $\left| \Psi_{0} \right\rangle$. The indices $i,j,k,\ldots$ label occupied spinors, and $a,b,c,\ldots$ label virtual spinors. The similarity-transformed Hamiltonian is defined as
\begin{equation}
\label{eqn7}
\bar{H} = e^{-\hat{T}} \hat{H}^{4c} e^{\hat{T}} ,
\end{equation}
and the cluster amplitudes are obtained by solving the projected equations
\begin{equation}
\label{eqn5}
    \left\langle \Psi^{abc\cdots}_{ijk\cdots} \right|\bar{H}\left| \Psi_{0} \right\rangle = 0 ,
\end{equation}
where $\left\langle \Psi^{abc\cdots}_{ijk\cdots} \right|$ are the excited determinants. The ground-state CC energy is then given by
\begin{equation}
\label{eqn6}
    E_{\text{CC}} = \left\langle \Psi_{0} \right|\bar{H}\left| \Psi_{0} \right\rangle .
\end{equation}
When $\hat{T}$ is truncated at $\hat{T}_1+\hat{T}_2$ (CCSD), the iterative cost scales as $\mathcal{O}(n^6)$ and the storage requirement as $\mathcal{O}(n^4)$, mainly due to the two-electron integrals and the doubles amplitudes. Including the full triple excitations, $\hat{T}=\hat{T}_{1}+\hat{T}_{2}+\hat{T}_{3}$, leads to the CCSDT method, for which the iterative cost increases to $\mathcal{O}(n^8)$ and the storage requirement to $\mathcal{O}(n^6)$. The increase in storage comes from the six-index triples amplitudes, which quickly become the bottleneck.

In the EOM framework, the $k$-th electron-attached $(N+1)$-electron state is generated by the action of a linear operator $\hat{R}_k$ on the CC ground state,
\begin{equation}
\label{eqn10}
|\Psi_k\rangle = \hat{R}_k \left|\Psi_{\mathrm{CC}}\right\rangle ,
\end{equation}
where
\begin{equation}
\begin{aligned}
\label{eqn12}
    \hat{R}_{k} = \sum_{a} r^{a} \left\{ \hat{a}^{\dagger}_{a} \right\}
     & + \sum_{\substack{a<b \\ i}} r^{ab}_{i} \left\{ \hat{a}_{a}^{\dagger} \hat{a}_{b}^{\dagger} \hat{a}_{i} \right\}\\ & +\sum_{\substack{a<b<c \\ i<j}} r^{abc}_{ij} \left\{ \hat{a}_{a}^{\dagger}\hat{a}_{b}^{\dagger}\hat{a}_{c}^{\dagger}\hat{a}_{j} \hat{a}_{i} \right\}
    + \cdots
\end{aligned}
\end{equation}
The attachment energy of the $k$-th state, $\omega_k = E_k - E_{\text{CC}}$, is obtained by solving
\begin{equation}
\label{eqn13}
    \left[ \bar{H},\hat{R}_{k} \right]\left| \Psi_{0} \right\rangle = \left(E_{k}- E_{\text{CC}} \right)\hat{R}_{k}\left| \Psi_{0} \right\rangle = \omega_{k}\hat{R}_{k}\left| \Psi_{0} \right\rangle ,
\end{equation}
and the corresponding EA is $-\omega_k$. Since $\bar{H}$ is non-Hermitian, its left and right eigenvectors are not the same. The left eigenvectors are obtained from
\begin{equation}
\label{eqn13L}
    \left\langle \Psi_{0} \right| \hat{L}_{k} \left( \bar{H} - E_{\text{CC}} \right) = \omega_{k} \left\langle \Psi_{0} \right| \hat{L}_{k} ,
\end{equation}
where $\hat{L}_k$ is the corresponding de-excitation operator,
\begin{equation}
\begin{aligned}
\label{eqn12L}
    \hat{L}_{k} = \sum_{a} l_{a} \left\{ \hat{a}_{a} \right\}
     & + \sum_{\substack{a<b \\ i}} l_{ab}^{i} \left\{ \hat{a}_{i}^{\dagger} \hat{a}_{b} \hat{a}_{a} \right\}\\ & +\sum_{\substack{a<b<c \\ i<j}} l_{abc}^{ij} \left\{ \hat{a}_{i}^{\dagger}\hat{a}_{j}^{\dagger}\hat{a}_{c}\hat{a}_{b} \hat{a}_{a} \right\}
    + \cdots
\end{aligned}
\end{equation}
The left and right eigenvectors satisfy the biorthonormality condition
\begin{equation}
\label{eqn14}
  \left\langle \Psi_{0} \right|
  \hat{L}_{i} \hat{R}_{j} \left| \Psi_{0} \right\rangle =\delta_{ij} .
\end{equation}
In the EA-EOM-CCSD method, $\hat{T}$ is truncated at doubles, and $\hat{R}_k$ and $\hat{L}_k$ are truncated after the $2p1h$ terms. The EOM step then scales as $\mathcal{O}(n^5)$. In the EA-EOM-CCSDT method, the ground state is described at the CCSDT level, and the $3p2h$ terms are included in $\hat{R}_k$ and $\hat{L}_k$, which increases the cost of the EOM step to $\mathcal{O}(n^7)$. In both cases, the EOM eigenvalue problem is solved using the Davidson iterative diagonalization scheme.\cite{HIRAO1982246}

\subsection{Approximate Treatment of Triples}

The high cost of EA-EOM-CCSDT comes mainly from the ground-state $\hat{T}_3$ amplitudes and their coupling to the $3p2h$ part of the electron-attachment operator. Several iterative and non-iterative approximations to EOM-CCSDT have been developed in the non-relativistic domain, which include the effect of triple excitations at a much lower cost.\cite{CCSD_T_EOM1995,CCSD_star_1996, CCSD_star_1997,CC31997,CR_CCSDt2004,CCSDTA_2016} One of the most popular among them is the EOM-CCSD(T)(a)$^{*}$ approach of Matthews and Stanton.\cite{CCSDTA_2016} Instead of solving the full ground-state triples equations, this approach constructs the leading triples amplitudes from the CCSD doubles amplitudes. The first non-zero contribution of the triples appears at second order in M{\o}ller--Plesset perturbation theory:
\begin{equation}
\label{eqn15}
\left(t_{ijk}^{abc}\right)^{[2]}
=
\frac{\langle \Psi_{ijk}^{abc} |
[\hat{V},\hat{T}_{2}]
| \Psi_{0} \rangle}{D_{ijk}^{abc}} ,
\end{equation}
where $\hat{V}$ is the fluctuation potential, $\hat{T}_2$ is the CCSD doubles operator, and $D_{ijk}^{abc}=\epsilon_i+\epsilon_j+\epsilon_k-\epsilon_a-\epsilon_b-\epsilon_c$. The orbital energies $\epsilon_p$ are defined in a semi-canonical basis, in which the occupied--occupied and virtual--virtual blocks of the Fock matrix are diagonal, $f_{ij}=\delta_{ij}\epsilon_i$ and $f_{ab}=\delta_{ab}\epsilon_a$. The triples operator $\hat{T}_{3}^{[2]}$ built from these amplitudes is then used to obtain the leading corrections to the CCSD singles and doubles amplitudes,
\begin{equation}
\label{eqn16}
\begin{aligned}
\Delta t_{i}^{a}
&=
\frac{\langle \Psi_{i}^{a} |
[\hat{V},\hat{T}_{3}^{[2]}]
| \Psi_{0} \rangle}{D_{i}^{a}} ,
\\[4pt]
\Delta t_{ij}^{ab}
&=
\frac{\langle \Psi_{ij}^{ab} |
[\hat{F}+\hat{V},\hat{T}_{3}^{[2]}]
| \Psi_{0} \rangle}{D_{ij}^{ab}} ,
\end{aligned}
\end{equation}
where $\hat{F}$ is the Fock operator, $D_i^a=\epsilon_i-\epsilon_a$, and $D_{ij}^{ab}=\epsilon_i+\epsilon_j-\epsilon_a-\epsilon_b$. Adding these corrections to the converged CCSD amplitudes gives the corrected singles and doubles amplitudes
\begin{equation}
\label{eqn18}
\begin{aligned}
\left(t_{i}^{a}\right)^{\mathrm{CCSD(T)(a)}}
&= t_{i}^{a}+\Delta t_{i}^{a},
\\
\left(t_{ij}^{ab}\right)^{\mathrm{CCSD(T)(a)}}
&= t_{ij}^{ab}+\Delta t_{ij}^{ab}.
\end{aligned}
\end{equation}
These corrected amplitudes, together with the required direct contributions from $\left(t_{ijk}^{abc}\right)^{[2]}$, define the approximate similarity-transformed Hamiltonian $\bar{H}_{\mathrm{CCSD(T)(a)}}$. Following Matthews and Stanton,\cite{CCSDTA_2016} the residual couplings between the reference determinant and the excited determinants are removed, which gives the projected operator $\bar{H}^{0}_{\mathrm{CCSD(T)(a)}}$.

As in the IP case,\cite{Thapa_2026} the EA-EOM-CCSD(T)(a) method has four steps: (i) solution of the ground-state CCSD equations, (ii) evaluation of $\left(t_{ijk}^{abc}\right)^{[2]}$ and the corrections $\Delta t_{i}^{a}$ and $\Delta t_{ij}^{ab}$, (iii) construction of the required elements of $\bar{H}^{0}_{\mathrm{CCSD(T)(a)}}$, and (iv) solution of the EOM eigenvalue problem in the $1p+2p1h+3p2h$ space. Steps (ii) and (iii) involve non-iterative $\mathcal{O}(n^7)$ work, and step (iv) has an iterative $\mathcal{O}(n^7)$ cost. The overall scaling is therefore $\mathcal{O}(n^7)$, compared with $\mathcal{O}(n^8)$ for EA-EOM-CCSDT.\cite{CCSDTA_2016} However, keeping the $3p2h$ space explicitly requires $\mathcal{O}(n_o^2n_v^3)$ storage for the corresponding part of the EOM vectors, where $n_o$ and $n_v$ are the numbers of occupied and virtual spinors, respectively.

In EA-EOM-CCSD(T)(a)$^{*}$, the iterative eigenvalue problem is restricted to the $1p+2p1h$ space. The Hamiltonian in this space is constructed from the corrected amplitudes $\left(t_{i}^{a}\right)^{\mathrm{CCSD(T)(a)}}$ and $\left(t_{ij}^{ab}\right)^{\mathrm{CCSD(T)(a)}}$, and the direct contributions of $\left(t_{ijk}^{abc}\right)^{[2]}$ are kept in the $1p$--$2p1h$ coupling block. Both the left and right eigenvectors are obtained with this triples-corrected Hamiltonian. The remaining contribution of the $3p2h$ space is then included through a non-iterative star correction to the attachment energy. In this way, the $3p2h$ part of the EOM vectors never needs to be stored, although the triples moments still have to be evaluated for the energy correction. The star correction scales as $\mathcal{O}(n^6)$, but the overall method remains $\mathcal{O}(n^7)$ because of the ground-state triples. For the $k$-th electron-attached state, the correction is given by\cite{CCSD_star_1996,CCSD_star_1997,CCSDTA_2016}
\begin{equation}
\label{eqn19}
\Delta \omega_{\mathrm{EA}}^{*}
=
\frac{1}{12}
\sum_{ij}\sum_{abc}
\frac{
  \left[\widetilde{l}_{3}\right]_{abc}^{ij}
  \left[\widetilde{r}_{3}\right]_{ij}^{abc}
}{
  \omega_{k}+D_{ij}^{abc}
} ,
\end{equation}
where $\omega_k$ is the attachment energy obtained from the triples-corrected EA-EOM-CCSD calculation and $D_{ij}^{abc}=\epsilon_i+\epsilon_j-\epsilon_a-\epsilon_b-\epsilon_c$. The left and right triples moments, $\left[\widetilde{l}_{3}\right]_{abc}^{ij}$ and $\left[\widetilde{r}_{3}\right]_{ij}^{abc}$, couple the EA-EOM-CCSD eigenvectors to the $3p2h$ space:
\begin{equation}
\label{eqn20}
\begin{aligned}
\left[\widetilde{l}_{3}\right]_{abc}^{ij}
&=
\left\langle
\Psi_{0}
\middle|
\left(\hat{L}_{1}+\hat{L}_{2}\right)\bar{H}^{[1]}
\middle|
\Psi_{ij}^{abc}
\right\rangle,
\\
\left[\widetilde{r}_{3}\right]_{ij}^{abc}
&=
\left\langle
\Psi_{ij}^{abc}
\middle|
\left(
\bar{H}^{[2]}\hat{R}_{1}
+
\bar{H}^{[1]}\hat{R}_{2}
\right)
\middle|
\Psi_{0}
\right\rangle.
\end{aligned}
\end{equation}
Here, $\hat{R}_1$ and $\hat{R}_2$ are the $1p$ and $2p1h$ parts of $\hat{R}_k$ (Eq.~\ref{eqn12}), and $\hat{L}_1$ and $\hat{L}_2$ are the corresponding parts of $\hat{L}_k$ (Eq.~\ref{eqn12L}). $\left|\Psi_{ij}^{abc}\right\rangle$ is a $3p2h$ determinant with respect to the reference, and $\bar{H}^{[1]}$ and $\bar{H}^{[2]}$ are the first- and second-order parts of the similarity-transformed Hamiltonian in M{\o}ller--Plesset perturbation theory. The factor $1/12$ accounts for the unrestricted summation over the indices. The programmable expressions for the relativistic EA-EOM-CCSD(T)(a)$^{*}$ method are given in the Appendix.

An important advantage of the EA-EOM-CCSD(T)(a)$^{*}$ method is that no three-body amplitudes are stored, either for the ground state or for the electron-attached states. Its memory requirement is therefore comparable to that of EA-EOM-CCSD, while the dominant effects of triples in both the ground and the attached states are included perturbatively. If the ground-state triples contributions ($\Delta t_{i}^{a}$, $\Delta t_{ij}^{ab}$, and the direct $\left(t_{ijk}^{abc}\right)^{[2]}$ terms) are left out, the method reduces to the original EA-EOM-CCSD* approximation of Stanton and Gauss.\cite{CCSD_star_1996, CCSD_star_1997}

\subsection{X2CAMF Approximation and Cholesky Decomposition}
When a kinetically balanced basis is used, the two-electron integrals of the 4c Dirac--Coulomb Hamiltonian in Eq.~(\ref{eq:full4cH}) can be separated into spin-free (SF) and spin-dependent (SD) parts using the spin-separation formalism,\cite{dyall1997}
\begin{equation}
\label{eq:separation}
    g^{\text{4c}}_{pqrs}
    = g^{\text{4c,SF}}_{pqrs} + g^{\text{4c,SD}}_{pqrs} .
\end{equation}
Since spin--orbit interactions are mainly local in character, the SD part can be treated within the atomic mean-field (AMF) approximation,
\begin{equation}
\label{eq:amf}
    \frac{1}{4}\sum_{pqrs}g^{\text{4c,SD}}_{pqrs}\,\hat{a}_p^{\dagger}\hat{a}_q^{\dagger}\hat{a}_s\hat{a}_r
    \approx \sum_{pq}g^{\text{4c,AMF}}_{pq}\,\hat{a}_p^{\dagger}\hat{a}_q ,
\end{equation}
with
\begin{equation}
\label{eq:amf_integral}
    g^{\text{4c,AMF}}_{pq} = \sum_{A}\sum_{i_A} n_{i_A}\, g^{\text{4c,SD}}_{p i_A q i_A} ,
\end{equation}
where $A$ runs over the atoms in the molecule, $i_A$ labels the occupied spinors of atom $A$, and $n_{i_A}$ is the corresponding occupation number. The 4c Dirac--Coulomb Hamiltonian within the AMF approximation can then be written as
\begin{equation}
\label{eq:4camf}
\begin{aligned}
    \hat{H}^{\text{4c}} \approx \sum_{pq}h^{\text{4c}}_{pq}\,\hat{a}_p^{\dagger}\hat{a}_q
    &+ \frac{1}{4}\sum_{pqrs}g^{\text{4c,SF}}_{pqrs}\,\hat{a}_p^{\dagger}\hat{a}_q^{\dagger}\hat{a}_s\hat{a}_r \\
    &+ \sum_{pq}g^{\text{4c,AMF}}_{pq}\,\hat{a}_p^{\dagger}\hat{a}_q .
\end{aligned}
\end{equation}
This Hamiltonian is then transformed to the exact two-component (X2C) framework, which gives
\begin{equation}
\label{eq:x2camf}
\begin{aligned}
\hat{H}^{\text{X2CAMF}} = \sum_{pq} h^{\text{X2C-1e}}_{pq} \, \hat{a}^\dagger_p \hat{a}_q
&+ \frac{1}{4} \sum_{pqrs} g^{\text{2c,SF}}_{pqrs} \, \hat{a}^\dagger_p \hat{a}^\dagger_q \hat{a}_s \hat{a}_r \\
&+ \sum_{pq} g^{\text{2c,AMF}}_{pq} \, \hat{a}^\dagger_p \hat{a}_q ,
\end{aligned}
\end{equation}
where $h^{\text{X2C-1e}}_{pq}$ is the one-electron X2C Hamiltonian, and $g^{\text{2c,SF}}_{pqrs}$ and $g^{\text{2c,AMF}}_{pq}$ are the picture-change transformed SF two-electron integrals and AMF spin--orbit integrals, respectively. If the two-electron scalar picture-change effects are neglected, $g^{\text{2c,SF}}_{pqrs}$ in Eq.~(\ref{eq:x2camf}) can be replaced by the non-relativistic two-electron integrals $g^{\text{NR}}_{pqrs}$. The X2CAMF Hamiltonian then consists of an effective one-electron operator and the standard non-relativistic two-electron interaction,
\begin{equation}
\hat{H}^{\text{X2CAMF}} = \sum_{pq} h^{\text{X2CAMF}}_{pq} \, \hat{a}^\dagger_p \hat{a}_q
+ \frac{1}{4} \sum_{pqrs} g^{\text{NR}}_{pqrs} \, \hat{a}^\dagger_p \hat{a}^\dagger_q \hat{a}_s \hat{a}_r ,
\label{eq:hx2camf_final}
\end{equation}
with
\begin{equation}
h^{\text{X2CAMF}}_{pq} = h^{\text{X2C-1e}}_{pq} + g^{\text{2c,AMF}}_{pq} .
\label{eq:hx2camf_definition}
\end{equation}
In this way, the relativistic two-electron integrals never need to be computed, while the dominant relativistic effects, including spin--orbit coupling, are retained through the effective one-electron operator. This makes the X2CAMF Hamiltonian well suited for large systems containing heavy elements. Further details of the implementation used in the present work are given in Refs.~\cite{AMF2018, AMF2022}.

Even with the X2CAMF Hamiltonian, the storage of the four-center electron repulsion integrals (ERIs), especially those with four virtual indices, can still be a major memory bottleneck. To avoid this, we use the Cholesky decomposition (CD) of the ERIs.\cite{CD_orginal} In this approach, the positive semidefinite ERI matrix is represented by a set of Cholesky vectors (CVs),\cite{chol2024, CD_CCSD_2025, CD_IP_2025} and the ERIs in the atomic orbital (AO) basis are approximated as
\begin{equation}
\label{eq:cd}
(\mu\nu|\lambda\sigma) \approx \sum_{P}^{n_{\text{CD}}} L^P_{\mu\nu} L^P_{\lambda\sigma} ,
\end{equation}
where $\mu,\nu,\lambda,\sigma$ are AO indices, $L^P_{\mu\nu}$ is the $P$-th CV, and $n_{\text{CD}}$ is the number of CVs. We use the conventional one-step algorithm, in which the CVs are generated iteratively by picking the largest remaining diagonal element $(\mu\nu|\mu\nu)$ of the ERI matrix. The procedure stops when the largest remaining diagonal element falls below a predefined threshold $\tau$. The AO-basis CVs are then transformed to the molecular spinor basis using the spinor coefficients,
\begin{equation}
L^{P}_{pq} = \sum_{\mu\nu} C^{*}_{\mu p}\, L^{P}_{\mu\nu}\, C_{\nu q} .
\label{eq:lp_transform}
\end{equation}
The antisymmetrized two-electron integrals in the spinor basis are then obtained as
\begin{equation}
\langle pq || rs \rangle = \sum_P \left( L^P_{pr} L^P_{qs} - L^P_{ps} L^P_{qr} \right) .
\label{eq:antisym_integral_df}
\end{equation}
Since the integrals with three and four virtual indices dominate the memory requirement, our implementation stores only the integral blocks with at most two virtual indices. The $\langle ab||cd \rangle$ and $\langle ab||ci \rangle$ integrals are assembled from the CVs on the fly whenever they are needed. This leads to a large reduction in memory with only a small computational overhead.

\subsection{State-Specific Frozen Natural Spinors}
Frozen natural spinors (FNS) provide an efficient way to reduce the size of the virtual space and thereby the cost of relativistic wave-function based calculations. Among the different FNS schemes, MP2-based natural spinors give a good balance between accuracy and computational cost.\cite{fns_ccsd_2022, fns_ip_2022, sujan, fns_ucc_2024, thapa2026inclusionthreebodycorrectionrelativistic} In the present work, the MP2-based FNS are used for the ground-state CCSD calculations. They are constructed as follows.
\begin{enumerate}
  \item \textbf{Virtual--virtual block of the one-body density matrix:} The virtual--virtual block of the one-body reduced density matrix (1-RDM) is constructed from the MP2 amplitudes as
  \begin{equation}
    \label{eqn30}
    D_{ab} = \frac{1}{2}\sum_{cij} \frac{\langle ij||ac \rangle \langle bc||ij \rangle}{\epsilon_{ij}^{ac}\, \epsilon_{ij}^{bc}} ,
  \end{equation}
  where $\epsilon_{ij}^{ab}=\epsilon_i+\epsilon_j-\epsilon_a-\epsilon_b$.

  \item \textbf{Virtual natural spinors:} Diagonalization of $D$ gives the virtual natural spinors as the eigenvectors $V$, with the occupation numbers $\eta$ as the eigenvalues,
  \begin{equation}
    \label{eqn31}
    D V = V \eta .
  \end{equation}

  \item \textbf{Truncation:} Only the natural spinors with occupation numbers above a chosen cutoff are retained. The corresponding eigenvectors form the truncated matrix $\tilde{V}$, and the virtual--virtual block of the Fock matrix, $F_{vv}$, is transformed to this basis,
  \begin{equation}
    \label{eqn32}
    F^{\mathrm{NS}}_{vv} = \tilde{V}^{\dagger} F_{vv} \tilde{V} .
  \end{equation}

  \item \textbf{Semi-canonicalization:} $F^{\mathrm{NS}}_{vv}$ is diagonalized to obtain the semi-canonical virtual natural spinors $\tilde{Z}$ and their orbital energies $\tilde{\epsilon}$,
  \begin{equation}
    \label{eqn33}
    F^{\mathrm{NS}}_{vv}\tilde{Z} = \tilde{Z}\tilde{\epsilon} .
  \end{equation}

  \item \textbf{Final transformation:} The transformation matrix from the canonical virtual spinors to the truncated semi-canonical natural spinors is given by
  \begin{equation}
    \label{eqn34}
    U = \tilde{V}\tilde{Z} .
  \end{equation}
\end{enumerate}

While these natural spinors provide an adequate description of ground-state correlation\cite{fns_ccsd_2022, Visccher_2022, CD_CCSD_2025} and yield reliable ionization energies\cite{fns_ip_2022, CD_IP_2025} and double ionization potentials,\cite{Mukhopadhyay2026_DIP} their performance can be less satisfactory for electron-attached states.\cite{Mukhopadhyay2025_EAADC3} This limitation can be attributed to the significant variation in electron density between different electronic states. Incorporating state-specific information from lower-level methods into the density matrix provides a more balanced description and constitutes the basis of the state-specific (SS) natural spinor scheme.\cite{tamoghnass, Manna2024, mandal2026reducedcost} 

To include state-specific information in the truncation of the virtual space, we construct the density matrix using the EA-ADC(2) method, which scales as $\mathcal{O}(n^5)$. For the $\mu$-th electron-attached state, the virtual--virtual block of the one-particle reduced density matrix is written as
\begin{equation}
\label{eq:ss_density}
D_{ab}^{\mathrm{SS}}(\mu)
=
D_{ab}^{\mathrm{MP2}}
+
D_{ab}^{\mathrm{EA\text{-}ADC(2)}}(\mu) ,
\end{equation}
where $D_{ab}^{\mathrm{MP2}}$ and $D_{ab}^{\mathrm{EA\text{-}ADC(2)}}(\mu)$ are the virtual--virtual blocks of the one-particle reduced density matrices obtained from MP2 and EA-ADC(2), respectively. The first term describes the ground-state correlation, and the second brings in the state-specific information for the $\mu$-th electron-attached state. The SS-FNS basis is then generated from $D^{\mathrm{SS}}(\mu)$ following the same steps as for the MP2-based FNS described above.

In the conventional SS-FNS approach, the virtual space is different for each target state. The ground-state CCSD(T)(a) calculation, which involves an iterative $\mathcal{O}(n^6)$ CCSD step and a non-iterative $\mathcal{O}(n^7)$ triples step, therefore has to be repeated for every electron-attached state, and the cost increases rapidly with the number of states. To avoid these repeated calculations, we use a projected SS-FNS scheme. The CCSD(T)(a) amplitudes are computed only once in the truncated ground-state FNS basis and are then projected onto the truncated SS-FNS basis of each electron-attached state.

Let $\tilde{B}_{\mathrm{gr}}$ and $\tilde{B}_{\mu}$ be the matrices that transform the canonical virtual spinors to the truncated ground-state FNS basis and to the truncated SS-FNS basis of the $\mu$-th state, respectively. Both are of the form of $U$ in Eq.~(\ref{eqn34}), with the new basis vectors as columns. The transformation from the ground-state FNS basis to the SS-FNS basis is then
\begin{equation}
\label{eq:b_gr_mu}
\tilde{B}_{\mathrm{gr}\to\mu} = \tilde{B}_{\mu}^{\dagger}\tilde{B}_{\mathrm{gr}} ,
\end{equation}
and the singles and doubles amplitudes are transformed as
\begin{equation}
\label{eq:amp_projection}
\begin{aligned}
t_{i}^{a}(\mu) &= \sum_{a'} \left(\tilde{B}_{\mathrm{gr}\to\mu}\right)_{aa'}\, t_{i}^{a'} ,\\
t_{ij}^{ab}(\mu) &= \sum_{a'b'} \left(\tilde{B}_{\mathrm{gr}\to\mu}\right)_{aa'} \left(\tilde{B}_{\mathrm{gr}\to\mu}\right)_{bb'}\, t_{ij}^{a'b'} ,
\end{aligned}
\end{equation}
where the primed indices refer to the ground-state FNS basis. The occupied spinors are not truncated and are therefore not affected by this transformation. The EOM calculation for each target state is then carried out in its own truncated SS-FNS basis. To account for the remaining effect of the virtual-space truncation, a perturbative correction is added to the attachment energy of the $\mu$-th state,
\begin{equation}
\label{eq:fns_correction}
\begin{aligned}
\omega_{\mathrm{EOM}}^{\mathrm{corr}}(\mu)
= \omega_{\mathrm{EOM}}^{\mathrm{SS\text{-}FNS}}(\mu)
&+ \omega_{\mathrm{EA\text{-}ADC(2)}}^{\mathrm{canonical}}(\mu) \\
&- \omega_{\mathrm{EA\text{-}ADC(2)}}^{\mathrm{SS\text{-}FNS}}(\mu) .
\end{aligned}
\end{equation}
Here, the difference between the EA-ADC(2) energies in the canonical and SS-FNS bases gives an estimate of the truncation error, which is used to correct the EA-EOM-CCSD(T)(a)$^{*}$ result obtained in the truncated SS-FNS basis.

\subsection{Computational Details}

The method developed in this work is denoted as SS-FNS-EA-EOM-CCSD(T)(a)$^{*}$. For comparison, the SS-FNS-EA-EOM-CCSD, SS-FNS-EA-EOM-CCSD*, and SS-FNS-EA-EOM-CCSDT methods have also been implemented in the same framework. All the methods are implemented in the development version of our in-house quantum chemistry package, BAGH.\cite{duttaBAGHQuantumChemistry2025_a} BAGH is written mainly in Python, and the computationally demanding parts are written in C++, Fortran, and Cython. It has interfaces to PySCF,\cite{pyscf1,pyscf2,pyscf3} GAMESS-US,\cite{gamess} socutils,\cite{wangXubwaSocutils2025_a} and DIRAC.\cite{DIRAC2026} The X2CAMF Hartree--Fock calculations are performed with the socutils package through its interface with BAGH.

\begin{figure}[tb]
    \centering
    \includegraphics[width=0.45\textwidth]{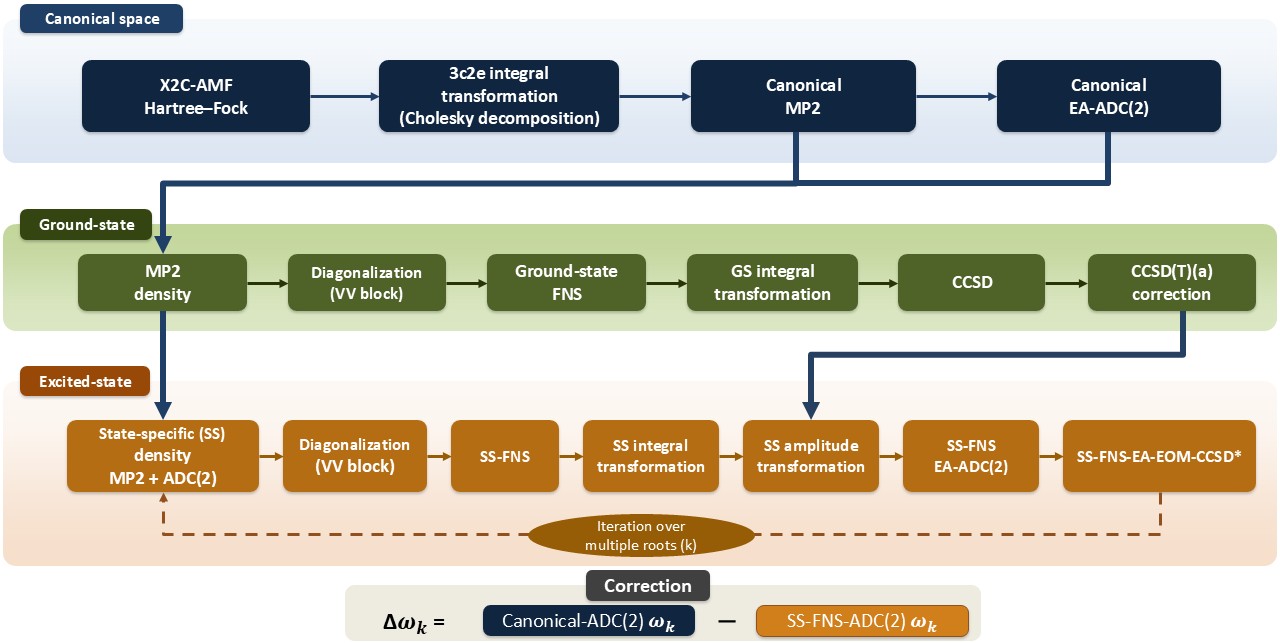}
    \caption{\justifying{Schematic representation of the CD-based projected SS-FNS-EA-EOM-CCSD(T)(a)$^{*}$ method.}}
    \label{fig:scheme}
\end{figure}

Figure~\ref{fig:scheme} shows the computational workflow of the projected SS-FNS-EA-EOM-CCSD(T)(a)$^{*}$ method. The calculation proceeds through the following steps:
\begin{enumerate}
  \item An X2CAMF-SCF calculation is performed.
  \item A canonical MP2 calculation is carried out to generate the ground-state FNS basis.
  \item The ground-state CCSD equations are solved in the ground-state FNS basis, followed by the (T)(a) correction to obtain the CCSD(T)(a) amplitudes.
  \item In parallel, EA-ADC(2) calculations based on the canonical MP2 ground state are performed to generate the SS-FNS basis for each target electron-attached state.
  \item The canonical CD integrals and the ground-state CCSD(T)(a) amplitudes are transformed to the SS-FNS basis of each state.
  \item The EA-EOM-CCSD eigenvalue problem is solved with the triples-corrected Hamiltonian in the SS-FNS basis, followed by the perturbative star correction.
  \item The truncation correction of Eq.~(\ref{eq:fns_correction}) is added to the final attachment energy.
\end{enumerate}
Other variants of the method can be obtained by changing the level of theory used for the ground and electron-attached states. For example, using CCSD for the ground state and EA-EOM-CCSD for the attached states gives the SS-FNS-EA-EOM-CCSD method. Keeping the CCSD ground state and adding the EOM-CCSD* correction gives SS-FNS-EA-EOM-CCSD*. Finally, using CCSDT and EA-EOM-CCSDT for the ground and attached states, respectively, gives the SS-FNS-EA-EOM-CCSDT method. 
\section{\label{sec:level4}Results and Discussion}
\subsection{Benchmarking and Validation}

This section presents the benchmark of the SS-FNS-EA-EOM-CCSD(T)(a)$^{*}$ method for electron affinities (EAs). The effect of the virtual-space truncation in the projected SS-FNS scheme is studied first, and an appropriate SS-FNS threshold is chosen for the rest of the calculations. The accuracy of the EA-EOM-CCSD(T)(a)$^{*}$ method is then checked against full EA-EOM-CCSDT results obtained with the same SS-FNS scheme. To check the reliability of the X2CAMF Hamiltonian, the EA-EOM-CCSD(T)(a)$^{*}$ results with the X2CAMF Hamiltonian are compared with those from the 4c Dirac--Coulomb and spin-free Hamiltonians. The basis-set dependence of the EA values is also investigated to choose the basis set for the remaining calculations. A CD threshold of $10^{-3}$ has been used in all the calculations, which gives a good compromise between cost and accuracy. The frozen-core approximation has been used for all the systems, and the number of frozen core electrons for each atom is listed in Table~S1 of the Supplementary Material.

\subsubsection{Choice of Appropriate SS-FNS Threshold} 

\begin{figure}[htbp]
    \centering
    \includegraphics[width=0.45\textwidth]{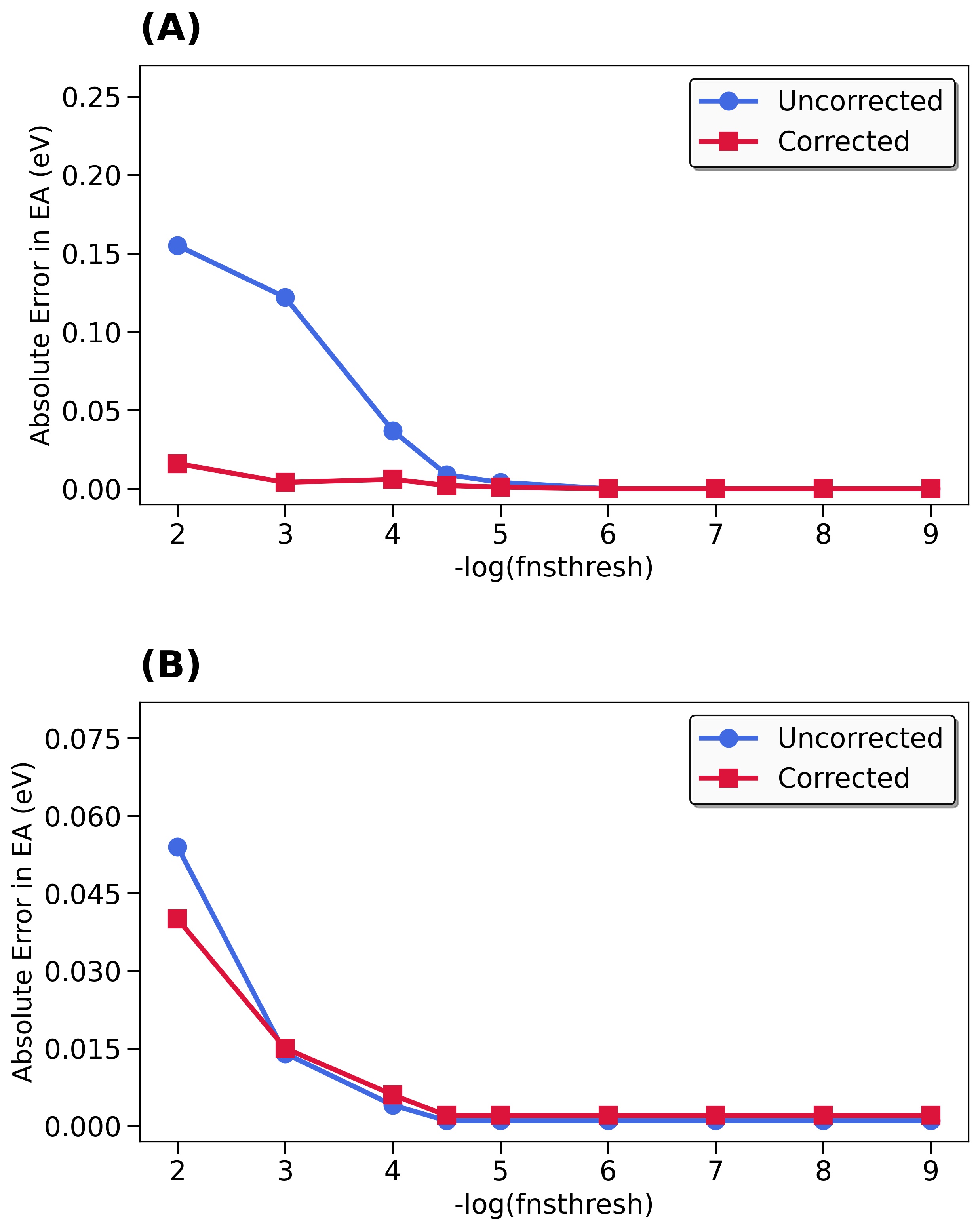}
    \caption{\justifying{(A) Absolute error in the EA of LiCl calculated with SS-FNS-EA-EOM-CCSD(T)(a)$^{*}$ as a function of the SS-FNS truncation threshold ($10^{-n}$) for the electron-attached state. (B) Absolute error in the EA as a function of the ground-state FNS truncation threshold, with the electron-attached-state threshold fixed at $10^{-5}$. }}
    \label{fig:error_thresh}
\end{figure}

To choose the truncation thresholds for the ground-state and electron-attached-state natural spinors, we have performed benchmark calculations on the LiCl molecule with the dyall.v4z basis set. Figure~\ref{fig:error_thresh} shows the error in the EA with respect to the canonical result (full virtual space) as a function of the truncation threshold for the SS-FNS-EA-EOM-CCSD(T)(a)$^{*}$ method. In Fig.~\ref{fig:error_thresh}(A), the SS-FNS threshold for the electron-attached state is varied, while the ground-state FNS threshold is kept at zero, i.e., no truncation. The uncorrected EA converges once the threshold goes below $10^{-4.5}$ and is fully converged at $10^{-5}$. The corrected EA converges faster and changes very little for thresholds of $10^{-4}$ and below. To be on the safe side, a threshold of $10^{-5}$ has been used for the electron-attached states in all the subsequent calculations.

With the threshold for the electron-attached state fixed at $10^{-5}$, the convergence of the EA with respect to the ground-state threshold is shown in Fig.~\ref{fig:error_thresh}(B). Both the corrected and uncorrected EAs show nearly the same convergence pattern and become stable for ground-state thresholds of $10^{-4.5}$ and below. Therefore, a ground-state threshold of $10^{-4.5}$ has been used in all the subsequent calculations. Since the corrected EAs converge much faster towards the canonical values [Fig.~\ref{fig:error_thresh}(A)], only the corrected results are reported in the rest of this paper.

\subsubsection{Comparison with EA-EOM-CCSDT}

\begin{figure}[htbp]
    \centering
    \includegraphics[width=0.45\textwidth]{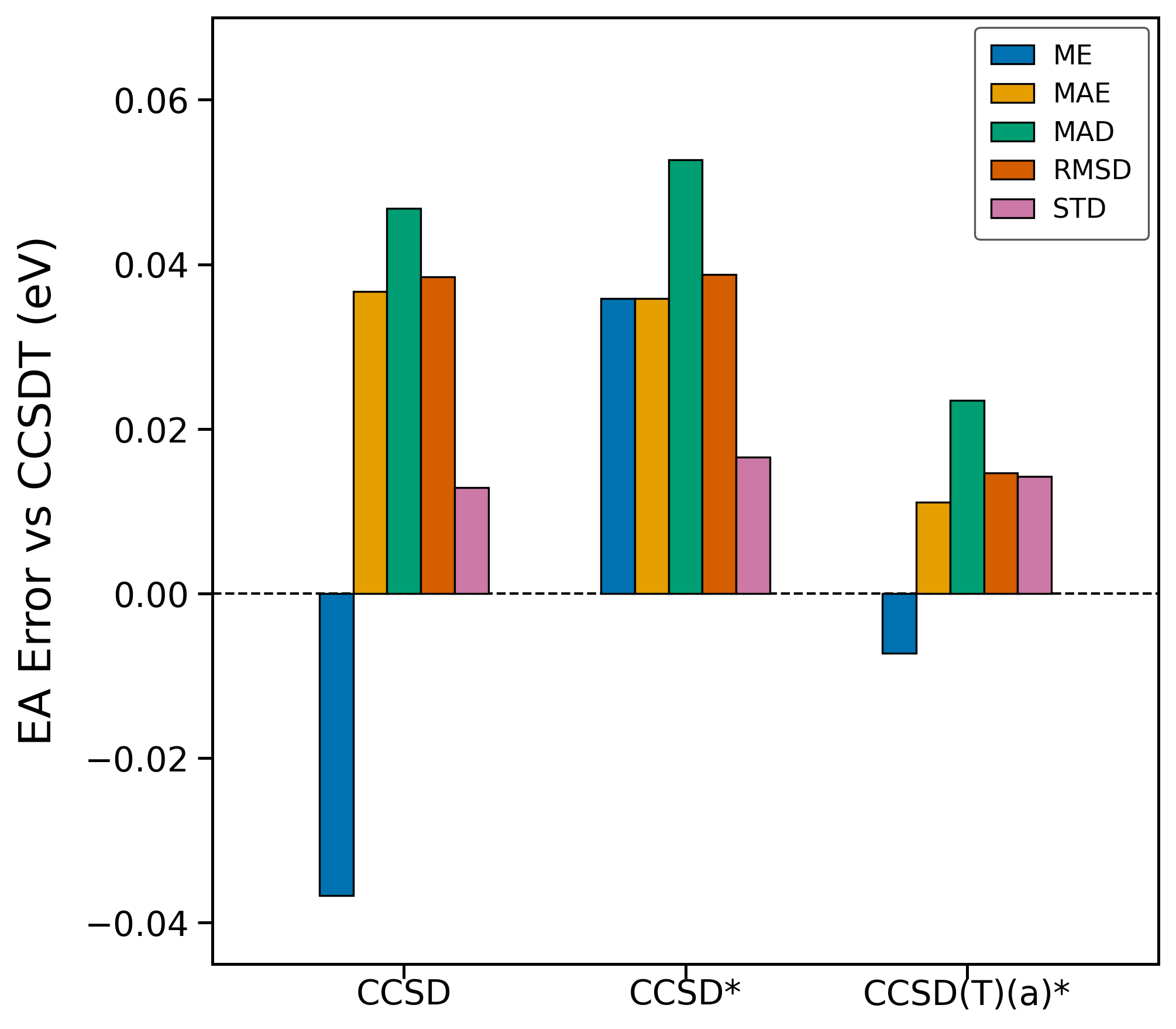}
    \caption{\justifying{Deviations of the EAs of the halogen atoms, obtained from different EA-EOM-CC methods using the dyall.v4z basis set, with respect to the corresponding EA-EOM-CCSDT values.}}
    \label{fig:full_EOMCCSDT_err}
\end{figure}

To check how closely EA-EOM-CCSD(T)(a)$^{*}$ reproduces EA-EOM-CCSDT, we have calculated the EAs of the halogen atoms with the dyall.v4z basis set. The deviations of the different methods from EA-EOM-CCSDT are shown in Fig.~\ref{fig:full_EOMCCSDT_err}. EA-EOM-CCSD(T)(a)$^{*}$ gives a clear improvement over EA-EOM-CCSD and is much closer to the EA-EOM-CCSDT values. EA-EOM-CCSD underestimates the EAs, and the triples correction removes most of this systematic error, leaving only a small negative bias, as seen from the mean error (ME). The mean absolute error (MAE) drops from 0.037 to 0.011~eV. The root-mean-square deviation (RMSD) decreases from 0.038 to 0.015~eV, while the standard deviation (STD) increases slightly from 0.013 to 0.014~eV. Therefore, the magnitude of the errors is substantially reduced, although their spread remains nearly unchanged. The maximum absolute deviation (MAD) also comes down from 0.047 to 0.024~eV. A similar trend was observed in our earlier work on relativistic ionization potentials (IPs).\cite{Thapa_2026}

On the other hand, EA-EOM-CCSD$^{*}$ does not provide a significant improvement over EA-EOM-CCSD. The STD increases from 0.013 to 0.017~eV, while the MAE decreases slightly from 0.037 to 0.036~eV. The RMSD increases from 0.038 to 0.039~eV, and the MAD increases from 0.047 to 0.053~eV. The ME changes from $-0.037$ to $0.036$~eV, indicating a reversal of the systematic error rather than a reduction in its magnitude. This suggests that correcting only the electron-attached states, without including the effect of triples on the ground state, leads to an unbalanced treatment of electron correlation. This is somewhat different from the IP case, where EOM-CCSD$^{*}$ gave a modest improvement over EOM-CCSD.\cite{Thapa_2026} However, it agrees with the trend reported by Jagau\cite{Jagau_2018} in his non-relativistic study of EAs. Overall, EA-EOM-CCSD(T)(a)$^{*}$ gives a more accurate and more balanced approximation to EA-EOM-CCSDT than EA-EOM-CCSD$^{*}$. Therefore, only the EA-EOM-CCSD(T)(a)$^{*}$ results are further discussed in the rest of this paper.

\subsubsection{Comparison with Four-Component Results}

\begin{figure}[htbp]
    \centering
    \includegraphics[width=0.45\textwidth]{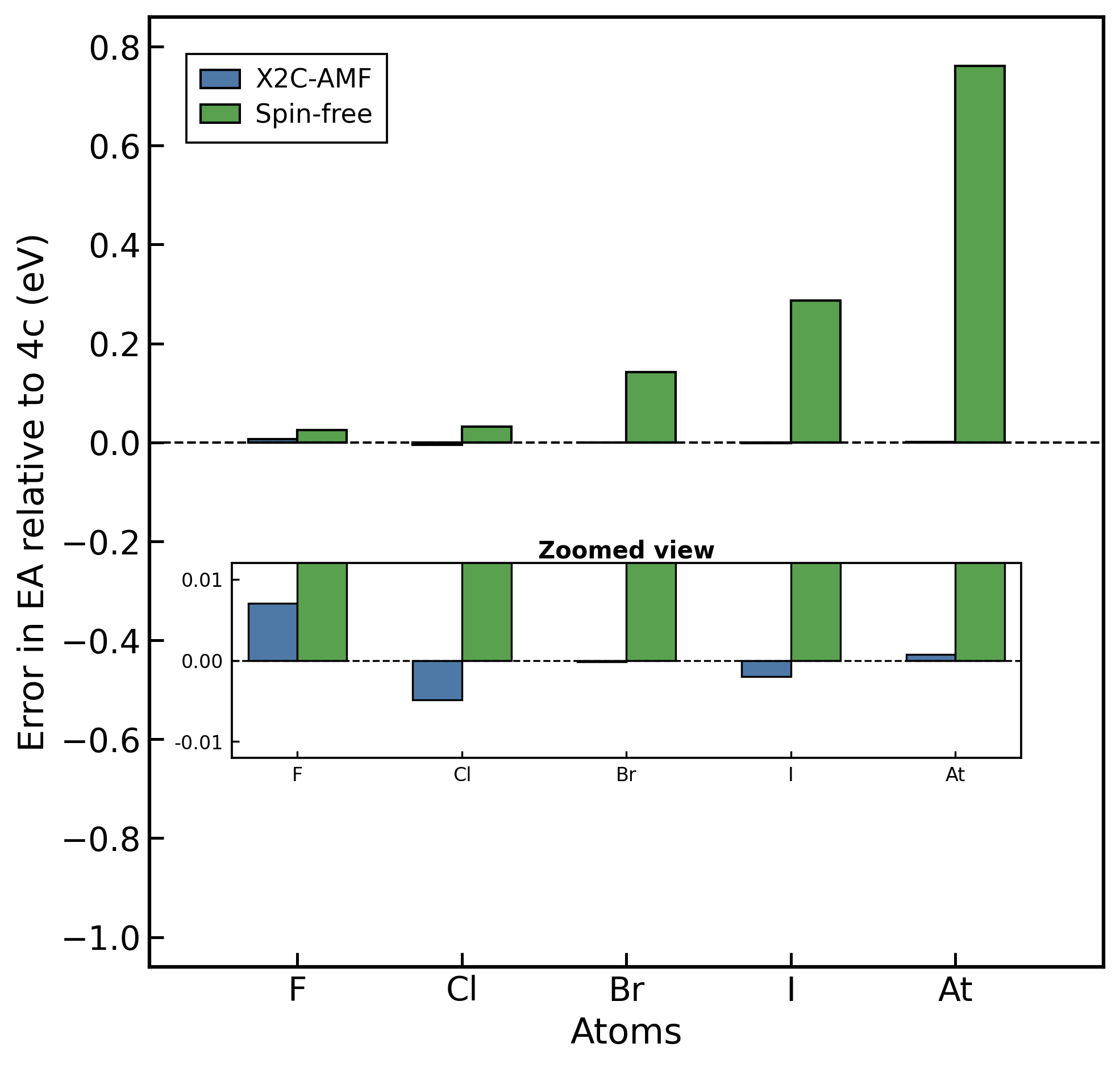}
    \caption{\justifying{Errors in the EAs of the halogen atoms, calculated with the X2CAMF and spin-free X2C Hamiltonians using the dyall.v3z basis set, relative to the corresponding 4c results.}}
\label{fig:4c_vs_2c}
\end{figure}

To check the accuracy of the X2CAMF Hamiltonian, we have calculated the EAs of the halogen atoms with the 4c Dirac--Coulomb, X2CAMF, and spin-free X2C Hamiltonians. The SS-FNS-EA-EOM-CCSD(T)(a)$^{*}$ method and the dyall.v3z basis set are used in all three cases. Figure~\ref{fig:4c_vs_2c} shows the errors with respect to the 4c results. The X2CAMF EAs agree with the 4c values to within 0.01~eV for all the atoms, and the error does not increase from F to At. The spin-free X2C Hamiltonian, on the other hand, overestimates the EA for all the halogens, and the error grows steadily down the group. It is below 0.05~eV for F and Cl, but exceeds 0.1~eV for Br and 0.7~eV for At. Since the X2CAMF results do not show this error, it comes mainly from the missing spin-orbit coupling in the spin-free Hamiltonian. Spin-orbit coupling stabilizes the $^2P_{3/2}$ ground state of the neutral atom, but has only a small effect on the closed-shell anion, and the EA is therefore too large when it is neglected. Thus, spin-orbit coupling has to be included for the EAs of the heavier halogens, and the X2CAMF Hamiltonian can be used in place of the 4c Hamiltonian with very little loss of accuracy.

\subsubsection{Basis-Set Convergence}

Accurate calculations of EAs generally require large basis sets with diffuse functions, since the excess electron is weakly bound and its density is spatially extended.\cite{EA_basis_1992, Shee_2018, 2022_dyall, 2024_Lr} To check the effect of the basis set, we have calculated the EA of the Cl atom and the vertical EA of the LiCl molecule with a series of dyall basis sets. The results are given in Table~\ref{tab:BASIS_EA}. The EA increases from dyall.v2z to dyall.v4z for both systems. For Cl, it increases from 2.430 to 3.452~eV and approaches the experimental value of 3.613~eV.\cite{Cl_EA_2025} For LiCl, the increase is from 0.388 to 0.535~eV. We have then added one, two, and three sets of diffuse functions to the dyall.v4z basis set. The first set has the largest effect and increases the EA by 0.057~eV for Cl and 0.021~eV for LiCl. The second set increases it further by 0.016~eV for Cl, but only by 0.001~eV for LiCl. The third set changes the EA by 0.001~eV or less for both systems. Therefore, two sets of diffuse functions are sufficient, and the doubly augmented basis sets give a good balance between computational cost and accuracy. The EA of Cl with the doubly augmented dyall.v4z basis set is still 0.088~eV below the experimental value, which suggests that the EA is not yet converged with respect to the cardinal number of the basis set. The doubly augmented dyall.vnz basis sets are used in all the subsequent calculations.

\begin{table*}[htbp]
\caption{\justifying{Convergence of the corrected EAs (eV) of Cl and LiCl with respect to the basis set.}}
\label{tab:BASIS_EA}
\begin{ruledtabular}
\begin{tabular}{lccccccc}
System & dyall.v2z & dyall.v3z & dyall.v4z & s-aug-dyall.v4z & d-aug-dyall.v4z & t-aug-dyall.v4z & Experiment \\
\hline
Cl   & 2.430 & 3.203 & 3.452 & 3.509 & 3.525 & 3.525 & 3.612720(44)\cite{Cl_EA_2025} \\
LiCl & 0.388 & 0.502 & 0.535 & 0.556 & 0.557 & 0.558 & --- \\
\end{tabular}
\end{ruledtabular}
\end{table*}

\subsection{Comparison with Experimental Electron Affinities}

We have tested the method further on a set of atoms and molecules for which accurate experimental EAs are available. The atomic set consists of the halogen atoms F, Cl, Br, I, and At, and the coinage-metal atoms Cu, Ag, and Au. The molecular set consists of the silver halides AgX ($X=\mathrm{Cl}$, Br, and I), for which both vertical and adiabatic EAs are calculated. For all the systems, the doubly augmented dyall.vnz basis sets ($n=2$, 3, and 4) are used, and the results are extrapolated to the complete basis set (CBS) limit using the Peterson--Dunning scheme.\cite{dunning1994}

\subsubsection{EA of Atoms}

The calculated EAs of the atoms are given in Table~\ref{tab:EA_atoms}. EA-EOM-CCSD underestimates the EAs of all the atoms, and the error goes up to 0.21~eV for F. 
The inclusion of triples corrections improves agreement with experiment for most of the cases. As in EA-EOM-CCSD, the EAs of the halogens are generally underestimated by EA-EOM-CCSD(T)(a)$^*$, whereas those of the coinage metals are overestimated. In both groups, however, the absolute deviations from experiment are reduced, except for I, where the small deviation of 0.003~eV obtained with EA-EOM-CCSD may be due to error cancellation.

\begin{table}[htbp]
\caption{\justifying{Calculated EAs (eV) of the halogen and coinage-metal atoms with EA-EOM-CCSD and EA-EOM-CCSD(T)(a)$^{*}$ at the CBS limit.}}
\label{tab:EA_atoms}
\begin{ruledtabular}
\begin{tabular}{lccc}
Atom & CCSD & CCSD(T)(a)$^{*}$ & Experiment \\
\hline
F  & 3.196 & 3.232 & 3.4011898(24)\cite{F_2001} \\
Cl & 3.583 & 3.619 & 3.612720(44)\cite{Cl_EA_2025} \\
Br & 3.272 & 3.337 & 3.363588(3)\cite{Br_1989} \\
I  & 3.056 & 3.078 & 3.0590465(36)\cite{I2_2009} \\
At & 2.326 & 2.380 & 2.41578(7)\cite{At_2020} \\
\hline
Cu & 1.070 & 1.289 & 1.23578(4)\cite{Cu_Ag_1998} \\
Ag & 1.256 & 1.335 & 1.30447(2)\cite{Cu_Ag_1998} \\
Au & 2.264 & 2.335 & 2.3086(7)\cite{Ag_Cu_1973} \\
\hline
MAD  & 0.2052 & 0.1692 & \\
MAE  & 0.0848 & 0.0458 & \\
RMSD & 0.1069 & 0.0666 & \\
STD  & 0.0695 & 0.0700 & \\
ME   & -0.0848 & -0.0121 & \\
\end{tabular}
\end{ruledtabular}
\end{table}

The triples correction reduces the MAE from 0.0848 to 0.0458~eV, i.e., by about 46\%, and the RMSD from 0.1069 to 0.0666~eV. The ME changes from $-0.0848$ to $-0.0121$~eV, which shows that the systematic underestimation of the EAs by EA-EOM-CCSD is largely removed. The STD remains nearly the same (0.0695 and 0.0700~eV), so the improvement comes mainly from the removal of this systematic error. Therefore, the triples contribution is important for accurate atomic EAs.

\subsubsection{EA of Molecules}
The calculated EAs of the AgX molecules are given in Table~\ref{tab:AgX_EA}. Both vertical and adiabatic EAs are calculated with EA-EOM-CCSD and EA-EOM-CCSD(T)(a)$^{*}$. The adiabatic EA is the energy difference between the neutral molecule and the anion, each at its own equilibrium geometry. It is obtained from two calculations, both with the neutral molecule as the reference. At the neutral geometry, the ground-state CC calculation gives the energy of the neutral molecule. At the anion geometry, the energy of the anion is obtained by adding the EA-EOM attachment energy to the ground-state energy of the neutral molecule at that geometry. The adiabatic EA is then given by
\begin{equation}
\begin{aligned}
\mathrm{EA}_{\mathrm{ad}} &= E^{0}_{\mathrm{GS}}(R^{0}) - E^{-}_{\mathrm{tot}}(R^{-}) \\[6pt]
E^{-}_{\mathrm{tot}}(R^{-}) &= E_{\mathrm{SCF}}(R^{-}) + E_{\mathrm{CC}}(R^{-}) + \omega(R^{-}) \\[4pt]
E^{0}_{\mathrm{GS}}(R^{0}) &= E_{\mathrm{SCF}}(R^{0}) + E_{\mathrm{CC}}(R^{0}).
\end{aligned}
\end{equation}
where $R^{0}$ and $R^{-}$ denote the equilibrium geometries of the neutral and anionic species, respectively, and $\omega(R^{-})$ is the attachment energy of the anionic state at $R^{-}$. The experimental equilibrium bond lengths for both the neutral and anionic species are taken from Ref.~\cite{silver_halide_2011} and are provided in Table~S2 of the Supplementary Material.

\begin{table*}[htbp]
\caption{\justifying{Calculated vertical and adiabatic EAs (eV) of AgX (X = Cl, Br, I) with EA-EOM-CCSD and EA-EOM-CCSD(T)(a)$^{*}$ at the CBS limit.}}
\label{tab:AgX_EA}
\begin{ruledtabular}
\begin{tabular}{lccccc}
 & \multicolumn{2}{c}{Vertical}
 & \multicolumn{2}{c}{Adiabatic}
 & Experiment\cite{silver_halide_2011} \\
\cmidrule(lr){2-3}
\cmidrule(lr){4-5}
Molecule &
CCSD &
CCSD(T)(a)$^\ast$ &
CCSD &
CCSD(T)(a)$^\ast$ &
\\
\hline
AgCl & 1.458 & 1.482 & 1.552 & 1.577 & 1.593(22) \\
AgBr & 1.479 & 1.532 & 1.580 & 1.609 & 1.623(21) \\
AgI  & 1.497 & 1.552 & 1.595 & 1.621 & 1.603(22) \\
\end{tabular}
\end{ruledtabular}
\end{table*}

EA-EOM-CCSD underestimates the experimental adiabatic EAs of all three molecules, by 0.041 and 0.043~eV for AgCl and AgBr, and by 0.008~eV for AgI. The triples correction increases the adiabatic EAs by 0.025--0.029~eV. For AgCl and AgBr, this reduces the error to 0.016 and 0.014~eV, respectively. For AgI, EA-EOM-CCSD(T)(a)$^{*}$ overestimates the experimental value by 0.018~eV, and EA-EOM-CCSD is closer to experiment. However, the experimental EAs have uncertainties of about 0.02~eV, and the EA-EOM-CCSD(T)(a)$^{*}$ values lie within these error bars for all three molecules, whereas the EA-EOM-CCSD values for AgCl and AgBr do not.

\subsection{Comparison with Experimental Excitation Energies}

Although EA-EOM-CC is designed for electron attachment, it can also be used to calculate excitation energies. For this purpose, the $(N-1)$-electron system is used as the reference, and electron attachment generates the states of the $N$-electron system. The lowest root corresponds to the ground state of the $N$-electron system, and the higher roots correspond to its excited states. The excitation energy of the $k$th state is then obtained as
\begin{equation}
E_{\mathrm{exc}}^{(k)} = \omega_{k} - \omega_{0} = \mathrm{EA}^{(0)} - \mathrm{EA}^{(k)},
\end{equation}
where $\omega_{0}$ and $\omega_{k}$ are the attachment energies of the lowest and the $k$th roots, and $\mathrm{EA}^{(0)}$ and $\mathrm{EA}^{(k)}$ are the corresponding EAs. This approach is useful for open-shell systems with one electron outside a closed shell, where a standard EE-EOM-CC treatment based on an open-shell reference can be difficult.\cite{10.1063/1.1527013, 1998_EE} We have used it to calculate the excitation energies of a few atoms and molecules.

\subsubsection{EE of Atoms}
We have chosen the alkali-metal atoms K, Rb, and Cs to test the method for atomic excitation energies (EEs). We have used doubly-augmented dyall.v4z for these calculations for these three atoms. These atoms have a doublet ground state with one electron outside a closed shell, and their cations are closed-shell. The cations, therefore, provide a good reference for the EA-EOM calculations. The EEs obtained with EA-EOM-CCSD and EA-EOM-CCSD(T)(a)$^{*}$ using SS-FNS are given in Table~\ref{tab:alkali_excitation}. Both methods agree well with experiment, and the deviations are below 0.03~eV for all the states. Both also give the correct order of the excited states, including the change in the order of the $^2S$ and $^2D$ states from K to Rb and Cs. EA-EOM-CCSD gives the $^2P$ and excited $^2S$ energies within 0.009~eV of experiment, but it overestimates the $^2D$ energies by 0.012--0.027~eV. The triples correction lowers all the EEs by 0.002--0.007~eV. This improves the $^2D$ states, but slightly increases the error for the $^2P$ states of Rb and Cs and for the excited $^2S$ states. As a result, the MAE remains 0.011~eV for both methods. The ME decreases from 0.007 to 0.003~eV, and the maximum absolute deviation and the RMSD decrease slightly, from 0.027 to 0.022~eV and from 0.014 to 0.013~eV, respectively. The STD increases marginally from 0.012 to 0.013~eV. Therefore, for the alkali atoms, the triples correction mainly reduces the systematic overestimation of the EEs, and the overall accuracy remains similar to that of EA-EOM-CCSD.

\begin{table}[htbp]
\caption{\justifying{Calculated excitation energies (eV) of the low-lying excited states of K, Rb, and Cs with EA-EOM-CCSD and EA-EOM-CCSD(T)(a)$^{*}$.}}
\label{tab:alkali_excitation}
\begin{ruledtabular}
\begin{tabular}{ccccc}
Atom & State & CCSD & CCSD(T)(a){*} & Experiment\cite{NIST_ASD} \\
\hline
K  & $^2P_{1/2}$ & 1.615 & 1.610 & 1.610 \\
   & $^2P_{3/2}$ & 1.622 & 1.618 & 1.617 \\
   & $^2S_{1/2}$ & 2.610 & 2.603 & 2.607 \\
   & $^2D_{5/2}$ & 2.697 & 2.692 & 2.670 \\
   & $^2D_{3/2}$ & 2.697 & 2.692 & 2.670 \\
\hline
Rb & $^2P_{1/2}$ & 1.558 & 1.554 & 1.560 \\
   & $^2P_{3/2}$ & 1.588 & 1.583 & 1.589 \\
   & $^2D_{5/2}$ & 2.412 & 2.409 & 2.400 \\
   & $^2D_{3/2}$ & 2.412 & 2.409 & 2.400 \\
   & $^2S_{1/2}$ & 2.493 & 2.487 & 2.496 \\
\hline
Cs & $^2P_{1/2}$ & 1.380 & 1.375 & 1.386 \\
   & $^2P_{3/2}$ & 1.448 & 1.443 & 1.455 \\
   & $^2D_{3/2}$ & 1.820 & 1.818 & 1.798 \\
   & $^2D_{5/2}$ & 1.832 & 1.829 & 1.810 \\
   & $^2S_{1/2}$ & 2.289 & 2.282 & 2.298 \\
\hline
\multicolumn{2}{l}{MAD} & 0.027 & 0.022 & \\
\multicolumn{2}{l}{MAE}   & 0.011 & 0.011 & \\
\multicolumn{2}{l}{RMSD}  & 0.014 & 0.013 & \\
\multicolumn{2}{l}{STD}   & 0.012 & 0.013 & \\
\multicolumn{2}{l}{ME}    & 0.007 & 0.003 & \\
\end{tabular}
\end{ruledtabular}
\end{table}

\begin{table*}[htbp]
\caption{\justifying{Calculated vertical and adiabatic excitation energies (eV) of ZnH, CdH, and HgH with EA-EOM-CCSD and EA-EOM-CCSD(T)(a)$^{*}$.}}\label{tab:excitation}
\begin{ruledtabular}
\begin{tabular}{ccccccc}
 & & \multicolumn{2}{c}{Vertical} & \multicolumn{2}{c}{Adiabatic} & \\
\cline{3-4} \cline{5-6}
Molecule & State &
CCSD & CCSD(T)(a)$^{*}$  &
CCSD & CCSD(T)(a)$^{*}$  &
Experiment\cite{huber2013molecular} \\
\hline
ZnH
& $^2\Pi_{1/2}$ & 2.895 & 2.935 & 2.857 & 2.890 & 2.886 \\
& $^2\Pi_{3/2}$ & 2.937 & 2.978 & 2.899 & 2.934 & --- \\
& $^2\Sigma_{1/2}^{+}$ & 5.058 & 5.152 & 5.041 & 5.136 & 5.094 \\
\hline
CdH
& $^2\Pi_{1/2}$ & 2.814 & 2.824 & 2.743 & 2.751 & 2.742 \\
& $^2\Pi_{3/2}$ & 2.939 & 2.950 & 2.868 & 2.877 & 2.866 \\
& $^2\Sigma_{1/2}^{+}$ & 4.950 & 4.944 & 4.943 & 4.968 & 4.984 \\
\hline
HgH
& $^2\Pi_{1/2}$ & 3.196 & 3.237 & 2.983 & 3.028 & --- \\
& $^2\Pi_{3/2}$ & 3.655 & 3.704 & 3.431 & 3.482 & 3.506 \\
& $^2\Sigma_{1/2}^{+}$ & 5.393 & 5.412 & 5.498 & 5.286 & --- \\
\end{tabular}
\end{ruledtabular}
\end{table*}

\subsubsection{EE of Molecules}
For molecules, we have chosen the group 12 metal hydrides MH ($M = \mathrm{Zn}$, Cd, and Hg). We have used the doubly augmented dyall.v4z basis set for the metal atoms and the dyall.v4z basis set for H. Like the alkali atoms, these molecules have a doublet ground state, and their cations are closed-shell. For each molecule, we have calculated the vertical and adiabatic EEs of three low-lying excited states, $^2\Pi_{1/2}$, $^2\Pi_{3/2}$, and $^2\Sigma^{+}_{1/2}$. The adiabatic EEs are obtained in the same way as the adiabatic EAs, using the experimental equilibrium bond lengths from Ref.~\cite{huber2013molecular}. The results are given in Table~\ref{tab:excitation}. The adiabatic values are compared with experiment, and the vertical values are listed for completeness. EA-EOM-CCSD underestimates the adiabatic EEs for most of the states, and the error reaches 0.075~eV for the $^2\Pi_{3/2}$ state of HgH. The triples correction removes a large part of this error. It brings the $^2\Pi_{3/2}$ energy of HgH to within 0.024~eV of experiment, and it reduces the error for the $^2\Sigma^{+}$ state of CdH from 0.041 to 0.016~eV. For the $^2\Sigma^{+}$ state of ZnH, the triples correction overshoots, and EA-EOM-CCSD(T)(a)$^{*}$ overestimates the experimental value by 0.042~eV. The triples correction does not help for the $^2\Pi$ states of CdH. Here, EA-EOM-CCSD is already within 0.002~eV of experiment, and the triples correction increases the error to about 0.01~eV. For the six states with experimental data, the MAE decreases from 0.034~eV with EA-EOM-CCSD to 0.018~eV with EA-EOM-CCSD(T)(a)$^{*}$, and the maximum absolute deviation decreases from 0.075 to 0.042~eV. Therefore, the triples correction improves the adiabatic EEs of the group 12 hydrides, although the improvement is not uniform across all the states.

\section{\label{sec:level5}Conclusion}
We have developed and implemented a perturbative triples correction scheme for relativistic EA-EOM-CC calculations, EA-EOM-CCSD(T)(a)$^{*}$. The method accounts for the effect of triples on both the ground and electron-attached states. Its iterative cost is the same as that of EA-EOM-CCSD, and only a non-iterative $\mathcal{O}(n^7)$ step is added, whereas EA-EOM-CCSDT has an iterative $\mathcal{O}(n^8)$ cost. The triples amplitudes are never stored, so the storage requirement stays close to that of EA-EOM-CCSD instead of growing as $\mathcal{O}(n^6)$. For the halogen atoms, EA-EOM-CCSD(T)(a)$^{*}$ reproduces the EA-EOM-CCSDT results with an MAE of about 0.01~eV. The use of the X2CAMF Hamiltonian with Cholesky decomposition reduces the memory requirement further, and the resulting EAs agree with the four-component values to within 0.01~eV.

The projected SS-FNS scheme lowers the cost further. In the conventional SS-FNS approach, the virtual space is different for each target state, and the ground-state CCSD(T)(a) calculation, including its $\mathcal{O}(n^7)$ triples step, has to be repeated for every state. In the projected scheme, the ground-state amplitudes are calculated only once in the ground-state FNS basis and are then projected onto the SS-FNS basis of each state. This removes the repeated $\mathcal{O}(n^7)$ step, and the saving becomes larger as the number of target states increases. With truncation thresholds of $10^{-4.5}$ for the ground state and $10^{-5}$ for the electron-attached states, the results remain close to the untruncated canonical values.

Compared with experiment, EA-EOM-CCSD(T)(a)$^{*}$ gives an MAE of about 0.05~eV for the EAs of the halogen and coinage-metal atoms, and its adiabatic EAs of the silver halides lie within the experimental uncertainty. With a closed-shell cation as the reference, the same method gives the excitation energies of the alkali-metal atoms and the group 12 metal hydrides within 0.03 and 0.05~eV of experiment, respectively. EA-EOM-CCSD(T)(a)$^{*}$ with projected SS-FNS, therefore, provides an alternative to the relativistic Fock-space coupled-cluster method for high-accuracy calculations on open-shell systems containing heavy elements, particularly those that can be described as one electron outside a closed shell.

\section*{Supplementary Material}
The Supplementary Material includes the number of frozen-core electrons for each atom (Table~S1) and the experimental equilibrium bond lengths of the neutral and anionic AgX molecules (Table~S2).


\begin{acknowledgments}

The authors acknowledge support from IIT Bombay and DST-SERB CRG (Project No. CRG/2023/002558), and the IIT Bombay supercomputing facility and C-DAC supercomputing resources (PARAM Smriti and PARAM Brahma) for computational time. MT acknowledges DST for the INSPIRE fellowship and SM acknowledges support from the Prime Minister's Research Fellowship (PMRF). 
\end{acknowledgments}

\appendix
\section{Ground-State CCSD(T)(a) Triples Correction}

The working expressions for the ground-state CCSD(T)(a) correction, i.e., $\left(t_{ijk}^{abc}\right)^{[2]}$, $\Delta t_{i}^{a}$, and $\Delta t_{ij}^{ab}$, are given in Ref.~\cite{Thapa_2026}. For electron attachment, the only additional term is the direct contribution of $\left(t_{ijk}^{abc}\right)^{[2]}$ to the vvvo element $\bar{H}_{acek}$, which enters the $1p$--$2p1h$ block. This term is added to the $\bar{H}_{acek}$ element built from the corrected CCSD(T)(a) amplitudes.
\subsection{Corrected $\bar{H}$ Intermediate}
{\small
\begin{equation}
\label{eqn:Wacek_delta}
\bar{H}_{acek}^{\Delta}
=
-\frac{1}{2}
\sum_{ijb}
\left(t_{ijk}^{abc}\right)^{[2]}\,
\langle ij \Vert eb \rangle .
\end{equation}
}

\section{Star Triples Correction for EA-EOM-CCSD}
The $1p$ and $2p1h$ parts of the right and left EA-EOM vectors are denoted by
\begin{equation}
R
=
\left\{
r^{a},
r_{i}^{ab}
\right\},
\qquad
L
=
\left\{
l_{a},
l^{i}_{ab}
\right\}.
\end{equation}
The left and right triples moments in Eq.~(\ref{eqn19}) are evaluated as follows.

\subsection{Left Vector: $[\widetilde{l}_{3}]_{abc}^{ij}$}

\begin{equation}
\label{eqn:EA_X1L}
X_{1}^{L}
=
\langle ij \Vert ab \rangle\,
l_{c}.
\end{equation}

\begin{equation}
\label{eqn:EA_X2L}
X_{2}^{L}
=
\sum_{m}
\langle ji \Vert ma \rangle\,
l^{m}_{bc}.
\end{equation}

\begin{equation}
\label{eqn:EA_X3L}
X_{3}^{L}
=
\sum_{e}
\langle ie \Vert ab \rangle\,
l^{j}_{ce}.
\end{equation}

\begin{equation}
\label{eqn:EA_L3tilde}
\begin{aligned}
[\widetilde{l}_{3}]_{abc}^{ij}
&=
-\mathcal{P}(abc)\,X_{1}^{L}
-\mathcal{P}(abc)\,X_{2}^{L}
-\mathcal{P}(ij)\mathcal{P}(abc)\,X_{3}^{L}.
\end{aligned}
\end{equation}

\subsection{Right Vector: $[\widetilde{r}_{3}]_{ij}^{abc}$}

\begin{equation}
\label{eqn:EA_X1R}
X_{1}^{R}
=
\sum_{ef}
\langle bc \Vert ef \rangle\,
r^{f}\,
t_{ij}^{ae}.
\end{equation}

\begin{equation}
\label{eqn:EA_X2R}
X_{2}^{R}
=
\sum_{me}
\langle mc \Vert je \rangle\,
r^{e}\,
t_{im}^{ab}.
\end{equation}

\begin{equation}
\label{eqn:EA_X3R}
X_{3}^{R}
=
\sum_{m}
\langle am \Vert ij \rangle\,
r_{m}^{cb}.
\end{equation}

\begin{equation}
\label{eqn:EA_X4R}
X_{4}^{R}
=
\sum_{e}
\langle ba \Vert ei \rangle\,
r_{j}^{ce}.
\end{equation}

\begin{equation}
\label{eqn:EA_R3tilde}
\begin{aligned}
[\widetilde{r}_{3}]_{ij}^{abc}
&=
-\mathcal{P}(abc)\,X_{1}^{R}
+\mathcal{P}(ij)\mathcal{P}(abc)\,X_{2}^{R}
\\
&\quad
+\mathcal{P}(abc)\,X_{3}^{R}
-\mathcal{P}(ij)\mathcal{P}(abc)\,X_{4}^{R}.
\end{aligned}
\end{equation}

\subsection*{Permutation Notation}

{\small
\begin{flalign}
\mathcal{P}(ij)\,f(ij)
&=
f(ij)-f(ji),
&
\\[6pt]
\mathcal{P}(abc)\,f(abc)
&=
f(abc)
+
f(bca)
+
f(cab).
&
\end{flalign}
}

\bibliography{paper}

\end{document}